\documentclass[10pt,conference]{IEEEtran}

\usepackage{booktabs}
\usepackage{amssymb}
\usepackage{listings}
\usepackage{xspace}
\usepackage{url}
\usepackage{array}
\usepackage{graphicx}
\usepackage{tikz}
\usetikzlibrary{arrows.meta}
\usepackage{pgfplots}
\pgfplotsset{compat=1.18}
\usepackage{tcolorbox}

\newcommand{\kfloat}{\texttt{kfloat}\xspace}
\newcommand{\klaunch}{\texttt{klaunch}\xspace}

\newcolumntype{L}[1]{>{\raggedright\arraybackslash}p{#1}}

\definecolor{codebg}{HTML}{F6F7F9}
\definecolor{codeframe}{HTML}{C9CED6}
\definecolor{codekw}{HTML}{1F4E9E}
\definecolor{codety}{HTML}{0F6E56}
\definecolor{codecm}{HTML}{6B7280}
\definecolor{codeerr}{HTML}{B42318}
\lstdefinestyle{verus}{
  basicstyle=\ttfamily\footnotesize,
  keywords={fn,requires,ensures,let,if,else,axiom,broadcast,proof,spec,pub,open},
  keywordstyle=\color{codekw}\bfseries,
  emph={f32,bool,u32}, emphstyle=\color{codety},
  comment=[l]{//}, commentstyle=\color{codecm}\itshape,
  backgroundcolor=\color{codebg}, frame=single, rulecolor=\color{codeframe},
  framesep=4pt, xleftmargin=5pt, xrightmargin=5pt, aboveskip=6pt, belowskip=6pt,
}

\newenvironment{rqbox}{\begin{tcolorbox}[colback=builtfill, colframe=builtfill, boxrule=0pt,
  arc=2pt, left=4pt, right=4pt, top=3pt, bottom=3pt, boxsep=0pt]}{\end{tcolorbox}}

\usepackage[hidelinks]{hyperref}
\hypersetup{
  pdftitle={CuVerFlo: An Agentic Harness for Generating Formally Verified Rust CUDA Kernels},
  pdfauthor={Mahadi Hasan, Anamul Hoque Emtiaj, Xiayan Ji, Wenxi Wang},
}

\begin{document}

\title{CuVerFlo: An Agentic Harness for Generating Formally Verified Rust CUDA Kernels}
\author{
\IEEEauthorblockN{Mahadi Hasan}
\IEEEauthorblockA{\textit{University of Dhaka}\\
mdmahadi-2019917786@cs.du.ac.bd}
\and
\IEEEauthorblockN{Anamul Hoque Emtiaj}
\IEEEauthorblockA{\textit{BUET}\\
anamulhoqueemtiaj@gmail.com}
\and
\IEEEauthorblockN{Xiayan Ji}
\IEEEauthorblockA{\textit{University of Pennsylvania}\\
xjiae@seas.upenn.edu}
\and
\IEEEauthorblockN{Wenxi Wang}
\IEEEauthorblockA{\textit{University of Virginia}\\
wenxiw@virginia.edu}
}

\maketitle

\begin{abstract}
Rust is increasingly used to develop CUDA kernels.
Implementing these kernels requires substantial engineering effort, motivating the use of large language model (LLM) coding agents.
However, bugs in agent-generated kernels can silently corrupt numerical results, a serious risk in model training.
We therefore seek to formally verify that agent-generated Rust CUDA kernels satisfy their specifications.
Verus is a natural choice for this task, but verifying these kernels requires models of their single-precision arithmetic and parallel execution.
Moreover, agents may bypass proof obligations, and compiled kernels may deviate from the modeled behavior.
To address these challenges, we introduce CuVerFlo, an agentic harness that combines \texttt{kfloat}, a library of trusted floating-point axioms, with a trusted GPU execution model.
The harness uses Verus feedback to guide the agent as it refines the kernel and its proof, rejects specification changes and unauthorized assumptions, scans compiled Parallel Thread Execution (PTX) code for incompatible instructions, and runs verified kernels on the GPU, comparing their outputs with a verified oracle.
We evaluate CuVerFlo with frontier agents on 30 Rust CUDA kernel tasks spanning five operation groups. With a fixed budget of verifier calls per task, the best
agent solves all tasks, producing kernels that are formally verified and pass hardened tests designed to catch reward hacking. 

\end{abstract}

\section{Introduction}\label{sec:intro}
Rust is increasingly used to develop graphics processing unit (GPU) kernels that execute core machine learning operations. NVIDIA has introduced Rust programming models for its Compute Unified Device Architecture (CUDA) platform, and the Burn framework supports GPU computation through Rust-based backends~\cite{nvidia2026cudarust,elibol2026cutilerust,tracel2026burn}. Developing these kernels requires substantial engineering effort, motivating the use of large language model (LLM) coding agents to automate their implementation~\cite{ouyang2025kernelbench,zhang2026kernelbenchverified}. However, an incorrect kernel can run without crashing while silently producing wrong numerical results. During training, such errors can propagate through gradient computations and parameter updates, compromising the resulting model. As agents take on more kernel development, ensuring the correctness of their outputs becomes essential.

We therefore study whether LLM coding agents can generate formally verified Rust CUDA kernels and prove their correctness. 
Given a formal specification of a machine learning operation, an agent must produce both a kernel implementation and a proof that it satisfies the specification for all inputs meeting its preconditions.
The widely used Rust verifier Verus is a natural choice for this purpose: it supports executable code, specifications, and proofs within the same source file and provides feedback for iterative refinement~\cite{lattuada2023verus,lattuada2024verus,xie2026vericontest,yang2025verusage}.

Even with Verus, generating formally verified CUDA kernels presents several challenges.
Proving the specified outputs requires models of single-precision arithmetic and of how a kernel's threads together produce its output. Agents may also bypass proof obligations by changing specifications or introducing unauthorized assumptions, so verifier acceptance must be checked against the original task specification. Furthermore, compilation can introduce Parallel Thread Execution (PTX) instructions whose arithmetic behavior differs from the assumptions of the proof, so the compiled kernel must be checked against the model.

Prior work targets other aspects of kernel correctness (Section~\ref{sec:related}): benchmarks test kernels on sampled inputs~\cite{ouyang2025kernelbench,zhang2026kernelbenchverified}, formal tools check safety or equivalence to a reference kernel~\cite{betts2012gpuverify,he2026m2k,driscoll2026volta}, and prior GPU proof workflows prove functional correctness on a translation of the CUDA kernel or on a kernel written in a verification language~\cite{chatterjee2025proofwright,browne2026velvetvercors,martinez2026kuiper,martinez2026kuiperbench}. We instead let agents prove, with Verus~\cite{lattuada2023verus,lattuada2024verus}, that the same Rust source that is compiled for the GPU meets a single-precision specification for all admissible inputs.

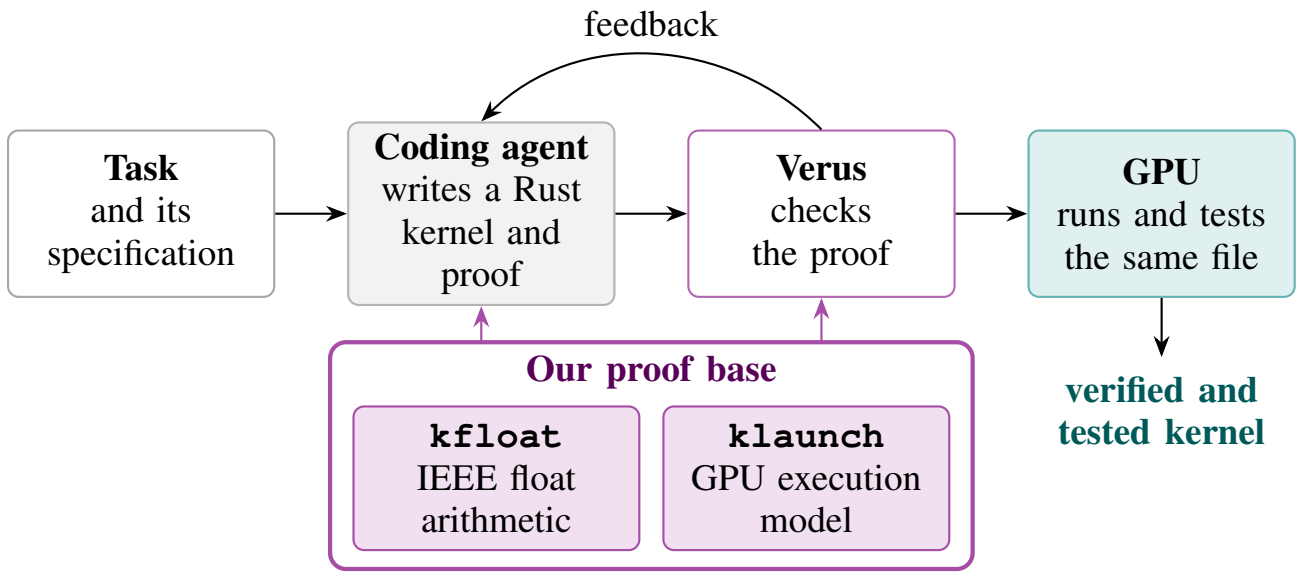
\begin{figure}[!h]
\centering
\begin{tikzpicture}[
  font=\scriptsize, >={Stealth[length=4pt]},
  box/.style={draw, rounded corners=2pt, align=center, text width=1.62cm, minimum height=1.1cm, inner sep=2pt},
  neu/.style={box, fill=white, draw=gray!70},
  agt/.style={box, fill=gray!10, draw=gray!60},
  ver/.style={box, fill=white, draw=violet!60},
  gpu/.style={box, fill=teal!12, draw=teal!60},
  pb/.style={draw=violet!70, fill=violet!12, rounded corners=2pt, align=center, text width=1.75cm,
             minimum height=0.95cm, inner sep=2pt},
]
  \node[neu] (op) at (0,0)    {\textbf{Task}\\and its\\specification};
  \node[agt] (ag) at (2.25,0) {\textbf{Coding agent}\\writes a Rust\\kernel and proof};
  \node[ver] (vs) at (4.5,0)  {\textbf{Verus}\\checks\\the proof};
  \node[gpu] (gp) at (6.75,0) {\textbf{GPU}\\runs and tests\\the same file};
  \draw[->] (op) -- (ag);
  \draw[->] (ag) -- (vs);
  \draw[->] (vs) -- (gp);
  \draw[->] (vs.north) to[out=135, in=45] node[above] {feedback} (ag.north);

  \draw[violet!70, thick, rounded corners=3pt] (1.25,-0.85) rectangle (5.5,-2.35);
  \node[font=\scriptsize\bfseries, text=violet!70!black] at (3.375,-1.05) {Our proof base};
  \node[pb] (kf) at (2.35,-1.75) {\texttt{\textbf{kfloat}}\\IEEE float\\arithmetic};
  \node[pb] (gm) at (4.4,-1.75)  {\texttt{\textbf{klaunch}}\\GPU execution\\model};
  \draw[->, violet!70] (2.25,-0.85) -- (ag.south);
  \draw[->, violet!70] (4.5,-0.85) -- (vs.south);

  \node[font=\scriptsize\bfseries, text=teal!70!black, align=center] (out) at (6.75,-1.3) {verified and\\tested kernel};
  \draw[->] (gp.south) -- (out.north);
\end{tikzpicture}
\caption{Overview. Given a task and its specification, a coding agent writes
a Rust CUDA kernel and a proof that the kernel meets the specification. Our proof base gives Verus
the meaning of floating-point arithmetic (\kfloat) and of GPU execution (\klaunch).
Verus checks the proof and returns feedback to the agent; the same file is then compiled and tested
on a GPU.}
\label{fig:overview}
\end{figure}

We introduce CuVerFlo, an agentic harness for generating formally verified Rust CUDA kernels (Fig.~\ref{fig:overview}). We first develop \kfloat, a library of trusted axioms that gives Verus the IEEE 754 semantics of the single-precision Rust operators used in our kernels, and \klaunch, a trusted GPU execution model. \klaunch connects proofs about individual threads to guarantees about the outputs of the full kernel. Together, they provide a proof base for formally verifying the generated kernel.

With this proof base in place, the agent starts from a kernel scaffold and a formal specification, then uses Verus feedback to refine both the Rust implementation and its proof. The harness rejects changes to the specification and unauthorized assumptions so that the proof addresses the original task. To detect arithmetic behavior that compilation may introduce, the harness screens the compiled PTX code for instructions incompatible with the pre-defined float-arithmetic model. It also runs the compiled kernel on GPU hardware and compares its outputs with a verified oracle.

Our contributions are as follows:
\begin{itemize}
    \item \textbf{A proof base for single-precision Rust CUDA kernels.} We provide \kfloat, a library of trusted axioms for the IEEE~754 semantics of Rust's single-precision basic arithmetic and comparisons, rounded to nearest-even, with which Verus can prove the single-precision results of kernels written in plain Rust. We also provide \klaunch, a trusted GPU execution model under which Verus verifies the kernel body once, for an arbitrary thread, proving that the thread writes only the output elements it owns, each exactly once, with the specified value; a trusted rule then lifts these per-thread claims to the whole output. Together, \kfloat and \klaunch form the \emph{proof base}, which enables Verus to prove that a Rust CUDA kernel meets its specification.
    \item \textbf{An agentic harness that generates, verifies and tests Rust CUDA kernels.} CuVerFlo guides the agent with Verus feedback, rejects changes to the specification and unauthorized assumptions, scans the PTX compiled from the verified source for instructions the proof base does not model, and tests the kernel on the GPU against a verified oracle and with NVIDIA’s Compute Sanitizer. It also runs the tests of KernelBench and KernelBench-Verified~\cite{ouyang2025kernelbench,zhang2026kernelbenchverified}.
   \item \textbf{A benchmark and an empirical evaluation.} We provide 30 KernelBench tasks spanning five operation groups, each with a reviewed specification and a reference kernel that is \emph{verified} and passes every GPU test, which shows that the task is solvable. With at most 10 \emph{verifier} calls per task, the best of four agents produces a \emph{verified} and \emph{confirmed} kernel for every task, and each of these kernels also passes KernelBench-Verified's hardened inputs~\cite{zhang2026kernelbenchverified}. More than half of the failing proof attempts fail on an obligation of \klaunch rather than on the kernel's specification.
\end{itemize}

\section{Problem Setup and Background}\label{sec:background}

This section gives the technical setting of the problem posed in Section~\ref{sec:intro}.
Section~\ref{sec:task} defines the task: its input is a PyTorch program with a specification
derived from it, and its output is a Rust CUDA kernel with a Verus proof that the kernel satisfies
the specification.

\subsection{Task}\label{sec:task}

Each task starts from a PyTorch program $P$ from KernelBench Level~1, which KernelBench classes as
a single-kernel operator, a basic building block of neural networks such as a matrix
multiplication, a softmax or a convolution~\cite{ouyang2025kernelbench}. From $P$, we write a
specification $S$ in Verus, once per task, that defines the output of $P$ for every input that
meets its precondition. A task is thus defined by:
\begin{itemize}
  \item \emph{Input:} the program $P$ and its specification $S$.
  \item \emph{Output:} a Rust CUDA kernel $K$ and a Verus proof that $K$ satisfies $S$.
\end{itemize}
A solution is accepted when Verus verifies the proof against the unmodified $S$;
Section~\ref{sec:grading} adds the checks that make this acceptance trustworthy.

The output includes a proof because tests cannot establish correctness. KernelBench accepts a
kernel whose output matches PyTorch on random inputs~\cite{ouyang2025kernelbench}.
KernelBench-Verified shows with hardened tests that these inputs are not enough: frontier models
write kernels that pass them and are still wrong~\cite{zhang2026kernelbenchverified}. We
therefore establish correctness by formal proof, which
holds for every input that meets the precondition of $S$.

Two properties of floating-point arithmetic prevent $S$ from being a direct transcription of $P$.
First, IEEE single precision has two zeros, and NaN values that are unordered with respect to
every value, including themselves~\cite{ieee7542019}; $S$ must define the output of $P$ on these
values. Second, floating-point addition is not associative, so the result of a sum depends on the
order of its terms, and PyTorch's GPU reductions follow an order of their own. $S$ therefore
defines the result for each summation order it permits, and $K$ declares the order it uses. $S$
thus agrees with $P$ up to the choice of summation order; Section~\ref{sec:harness} describes how
we check this agreement.

\subsection{Rust CUDA Kernels}\label{sec:rustkernels}

Several programming models compile Rust for NVIDIA GPUs. NVIDIA's CUDA Rust project offers two:
cuda-oxide, a SIMT model that compiles Rust ahead of time to PTX
through a custom compiler backend, and cuTile Rust, a tile model that compiles Rust through NVIDIA's
Tile IR when a kernel is first launched~\cite{nvidia2026cudarust,elibol2026cutilerust}. The
community Rust-CUDA project provides its own toolchain and libraries~\cite{rustgpu2025rustcuda},
and the Burn framework generates its GPU kernels through CubeCL~\cite{tracel2026burn,tracel2026cubecl}.
We use none of them, so that the code Verus verifies is compiled by the standard \texttt{rustc} alone, with no
code generator or macro in between.

A Rust CUDA kernel, in our setting, is a Rust function that \texttt{rustc} compiles for its built-in
\texttt{nvptx64-nvidia-cuda} target into PTX, which the driver translates to machine code when the
kernel is loaded. The kernel uses no library beyond Rust's \texttt{core} and our proof libraries
(Section~\ref{sec:method}): it is declared
\texttt{extern "ptx-kernel"} and reads its block and thread indices through the intrinsics of
\texttt{core::arch::nvptx}. A launch runs the function over a grid of thread blocks. Each thread
reads its block and thread indices and computes the part of the output those indices select.
A kernel receives raw pointers to its buffers. Rust checks neither the bounds of accesses through
raw pointers nor which threads write each element, and its type system says nothing about the
values a kernel computes. The proof must establish both.

\subsection{Verus}\label{sec:verus}

Verus~\cite{lattuada2023verus,lattuada2024verus} verifies Rust code against specifications written
in Rust syntax. Where the SMT solver Z3~\cite{demoura2008z3} cannot discharge a proof obligation on
its own, the programmer supplies proof code. Specifications and proofs are erased before
compilation, so the file that Verus verifies is the file that \texttt{rustc} compiles. Two
obstacles prevent applying Verus directly to GPU kernels.

\paragraph{Floating point}
GPU kernels consist mostly of floating-point arithmetic and comparisons. In the version we use
(0.2026.10.18), Verus can state properties of \texttt{f32} values in a specification, but its
standard library leaves the result of every executed floating-point operation unspecified,
comparisons included. For arithmetic, the reason is that Rust does not guarantee a deterministic
result: the bits of a NaN result are chosen non-deterministically~\cite{jung2024rfc3514}. The library instead records only that an operation ran on given operands and returned a
given result, a hook to which users can attach their own axioms. Without such axioms, no property
of a kernel's output can be established; Verus rejects even the function in Fig.~\ref{fig:axiom}a,
which returns whether its argument is positive. Later versions may specify more: an open pull
request adds optional axioms that assume IEEE~754 semantics for Rust's floating-point
operations~\cite{verus2026assumeieee}.

\paragraph{SIMT execution}
As Section~\ref{sec:rustkernels} describes, a kernel runs as many threads, each computing the part
of the output its indices select. The output is therefore established by all threads together;
in the kernels we consider, every element is written by exactly one thread. A Verus proof, in
contrast, concerns a single call of a function. Verified as a sequential function that receives
its thread index \texttt{i}, one thread of a kernel that copies \texttt{x} to \texttt{y} can prove
that it copied element \texttt{i}, but not that \texttt{y} equals \texttt{x}: that is a property of
the launch, not of any single call. Moreover, such a function holds \texttt{y} exclusively,
whereas the threads of a kernel share it, so a proof must also rule out two threads writing one
element.
Section~\ref{sec:proofbase} addresses the first obstacle with \kfloat and the second with \klaunch.

\section{Method}\label{sec:method}

Our design separates two questions: whether a Rust CUDA kernel can be proved correct in Verus at
all, and whether a proof that Verus verifies can be trusted. A small trusted proof base answers the
first, and a harness that checks every answer, the second.

\subsection{The \kfloat Library and the \klaunch GPU Model}\label{sec:proofbase}

This subsection addresses the two obstacles of Section~\ref{sec:verus}. \kfloat lets Verus reason
about the floating-point operations a kernel executes, and \klaunch, our GPU model, lets it reason about the
threads that execute them. Both are trusted and kept small. \kfloat consists of axioms that Verus
accepts without proof, defined in terms of IEEE~754; \klaunch also
relies on one rule outside Verus, stated in terms of how a GPU launch executes its threads.

\subsubsection{The \kfloat Library}\label{sec:kfloat}

\paragraph{From an executed operation to a fact}
For each executed floating-point operation, Verus's standard library leaves a record that the
operation ran on given operands and returned a given result. \kfloat turns this record into the
fact that the operation returned the IEEE result.
Fig.~\ref{fig:axiom} shows the mechanism on a comparison. When
\texttt{x > 0.0} executes and returns \texttt{o}, the standard library asserts only
\texttt{gt\_ensures(x, 0.0, o)}, a relation that carries no meaning, so the function of
Fig.~\ref{fig:axiom}a is rejected. The axiom \texttt{gt\_leaf} gives the relation a meaning:
whenever \texttt{gt\_ensures(a, b, o)} holds, \texttt{o} equals the comparison \texttt{a > b}
(Fig.~\ref{fig:axiom}b). With this axiom in scope, the function verifies. \kfloat contains 20 axioms (Table~\ref{tab:axioms}):
nine operator axioms, one for each of the four arithmetic operators and the five comparisons; four
that state that an operation with a NaN operand returns NaN; and seven optional axioms on rounding
error. Each operator axiom is triggered by the record of an executed operation, so
a kernel is written in plain Rust, and an agent never writes an axiom. \kfloat covers a subset of
IEEE~754 that is sufficient for our 30 tasks. It also offers further operations, which are not
guaranteed: no task exercises them.

\begin{figure}[t]
\begin{lstlisting}[style=verus]
// (a) rejected without kfloat
fn positive(x: f32) -> (o: bool)
    ensures o == (x > 0.0),
    (*@\color{codeerr}// error: postcondition not satisfied@*)
{
    x > 0.0
}

// (b) the axiom we add
axiom fn gt_leaf(a: f32, b: f32, o: bool)
    ensures gt_ensures(a, b, o)
        ==> o == (a > b);
\end{lstlisting}
\caption{Making a comparison provable. (a)~For the executed comparison, Verus's standard library
promises only \texttt{gt\_ensures(x, 0.0, o)}, so the postcondition fails. (b)~The axiom we add
connects that relation to the comparison; with it in scope, (a) verifies. Broadcast and trigger
annotations are omitted.}
\label{fig:axiom}
\end{figure}

\paragraph{Design challenges}
Outside its bit-vector mode, Verus also attaches no arithmetic to the operators in specifications, so even
\texttt{1.0 + 2.0 == 3.0} cannot be proved. \kfloat closes this gap too, without adding trust:
six facts, such as the commutativity of addition, are proved in Verus's bit-vector mode, and the
comparisons are defined from the sign, zero and NaN cases of their operands. Because IEEE~754 leaves
the bits of a NaN result open, the arithmetic axioms state equality up to NaN bits; exact equality
follows only when the result is known not to be NaN, and the comparison axioms are exact.

\paragraph{Soundness of the axioms}
Let $\mathcal{E}$ denote the set of executions that IEEE~754 and Rust's semantics permit for a
kernel on the target GPU. An axiom is \emph{sound} if it holds in every execution in $\mathcal{E}$,
and a set of axioms is sound if each of its axioms is sound. If the axioms of \kfloat are sound and
Verus itself is sound, every property that Verus proves from these axioms holds in every execution
in $\mathcal{E}$; in particular, the axioms are consistent.
Verus does not check soundness, and an unsound axiom fails silently. While exploring the design, we
found two individually plausible axioms that together let Verus prove false without any warning:
that an executed \texttt{==} compares bits, and that two zeros compare equal. They contradict each
other on $+0.0$ and $-0.0$, which have different bits but compare equal.
Each group of axioms is therefore justified against IEEE~754 and Rust's semantics, and backed by a
check that runs once before any experiment and again, as part of the grader, on every answer
(Table~\ref{tab:axioms}). These checks increase confidence
in the axioms but do not prove them. Besides these axioms, the proof base trusts the specifications
of 25 functions whose bodies run on the GPU: the memory operations of \klaunch and the
floating-point functions some tasks use, such as the exponential and the logarithm.
GPU self-tests compare three of them with the host: the exponential on every \texttt{f32} input,
fused multiply-add and TF32 rounding.

\begin{table}[t]
\caption{The trusted axioms of \kfloat, why we believe them, and the check behind each.}
\label{tab:axioms}
\centering
\footnotesize
\setlength{\tabcolsep}{4pt}
\begin{tabular}{@{}L{0.17\columnwidth}r@{\hspace{6pt}}L{0.31\columnwidth}L{0.33\columnwidth}@{}}
\toprule
Group & Axioms & Justification & Check \\
\midrule
Operators & 9 & IEEE round-to-nearest arithmetic and comparisons, as Rust guarantees for
  \texttt{f32} & PTX scan rejects other rounding modes and flush-to-zero; differential GPU tests
  of every answer \\
NaN propagation & 4 & IEEE~754, and the pinned functions, TF32 rounding and flushing: a NaN operand
  gives a NaN result & Differential GPU tests with NaN inputs; the pinned exponential on every
  \texttt{f32} input \\
Rounding (optional) & 7 & Error bounds of round-to-nearest; comparisons agree with the order of
  the reals & Proved at 41 boundary inputs without the axiom; 8 wrong variants rejected \\
Whole library & 20 & No contradiction among the axioms & Five false floating-point claims must
  fail to verify \\
\bottomrule
\end{tabular}
\end{table}

\subsubsection{The \klaunch GPU Model}\label{sec:gpumodel}

\klaunch addresses the SIMT obstacle of Section~\ref{sec:verus}.
It has three trusted parts: a launch rule, which gives each thread a token for every output
element it owns; memory operations, which require these tokens; and a rule outside Verus,
which lifts the threads' claims to the whole output.
Verus checks the kernel body once, for an arbitrary block and thread whose indices it receives as parameters. A plan fixed for
the whole launch states which thread writes each output element. When the body starts, the model
requires a proof that the plan gives every element exactly one owner, and issues the thread one
token for each element it owns (Fig.~\ref{fig:model}). A write requires the element's
token, not yet used, and marks it used, so a thread writes only its own elements, each at most
once. The body ends by proving a per-thread claim: every element it owns has been written with the
specified value.
This per-thread claim is all that Verus proves about the threads; by itself, \textbf{it is no
stronger than what one sequential call can prove} (Section~\ref{sec:verus}). The step to the whole output is a trusted
rule outside Verus, argued on paper: if every thread proves its per-thread claim and the plan gives
every element exactly one owner, then after the launch every element holds the specified value.
The rule also requires that the plan be the same for every thread, which
no single thread's proof can state; a lint checks it on the kernel's source. A verified lemma then
shows that this
launch claim is the kernel's specification; for the copy kernel, it is the claim that
\texttt{y} equals \texttt{x}.
The model is deliberately simple: it has no atomic or warp-level operations.

Like \kfloat, \klaunch is trusted: a wrong rule would let Verus accept an incorrect kernel
without warning. Its rules are therefore checked before any experiment. Each condition of a rule
has a test kernel in our artifact that Verus must reject at that condition. On the GPU, a sanitizer checks every
answer for out-of-bounds accesses and reads of uninitialized memory, and the differential tests
compare its entire output with the verified oracle, which also exercises the lift rule and the one-owner
rule on the tested inputs. The lift rule itself follows
the argument of GPUVerify~\cite{betts2012gpuverify}, but is not machine-checked.

\begin{figure}[t]
\begin{lstlisting}[style=verus]
// plan G: thread t of block b owns cell b*bdim+t
fn copy_body(bid: u32, tid: u32, x: &GlobalIn,
             out: &GlobalOut,
             Tracked(l): Tracked<Launch>)
             -> (r: Tracked<Map<int, OutTok>>)
    ensures body_post_bits(G, bid, tid, r@,
                           |o| bits(x.view()[o])),
{
    let tracked (_, _, mut om) = start(l);
    let o = bid*bdim + tid;  // o = tid: rejected
    if o < n {
        let tracked mut c = om.tracked_remove(o);
        out.write(o, x.read(o), Tracked(&mut c));
        proof { om.tracked_insert(o, c); }
    }
    Tracked(om)
}
\end{lstlisting}
\caption{One thread of the copy kernel under \klaunch, abridged. \texttt{start} requires a proof
that the plan \texttt{G} gives every output cell exactly one owner, and grants the thread a token
for each cell it owns (\texttt{om}); \texttt{write} consumes the cell's unwritten token. The
postcondition is a per-thread claim, which a trusted rule lifts to the whole output. With
\texttt{o = tid}, a thread of any block but the first asks for a token that the plan gives to
another thread, and Verus rejects the kernel.}
\label{fig:model}
\end{figure}

\subsection{End-to-End Harness for Generating Verus-Verified Rust CUDA Kernels}\label{sec:harness}

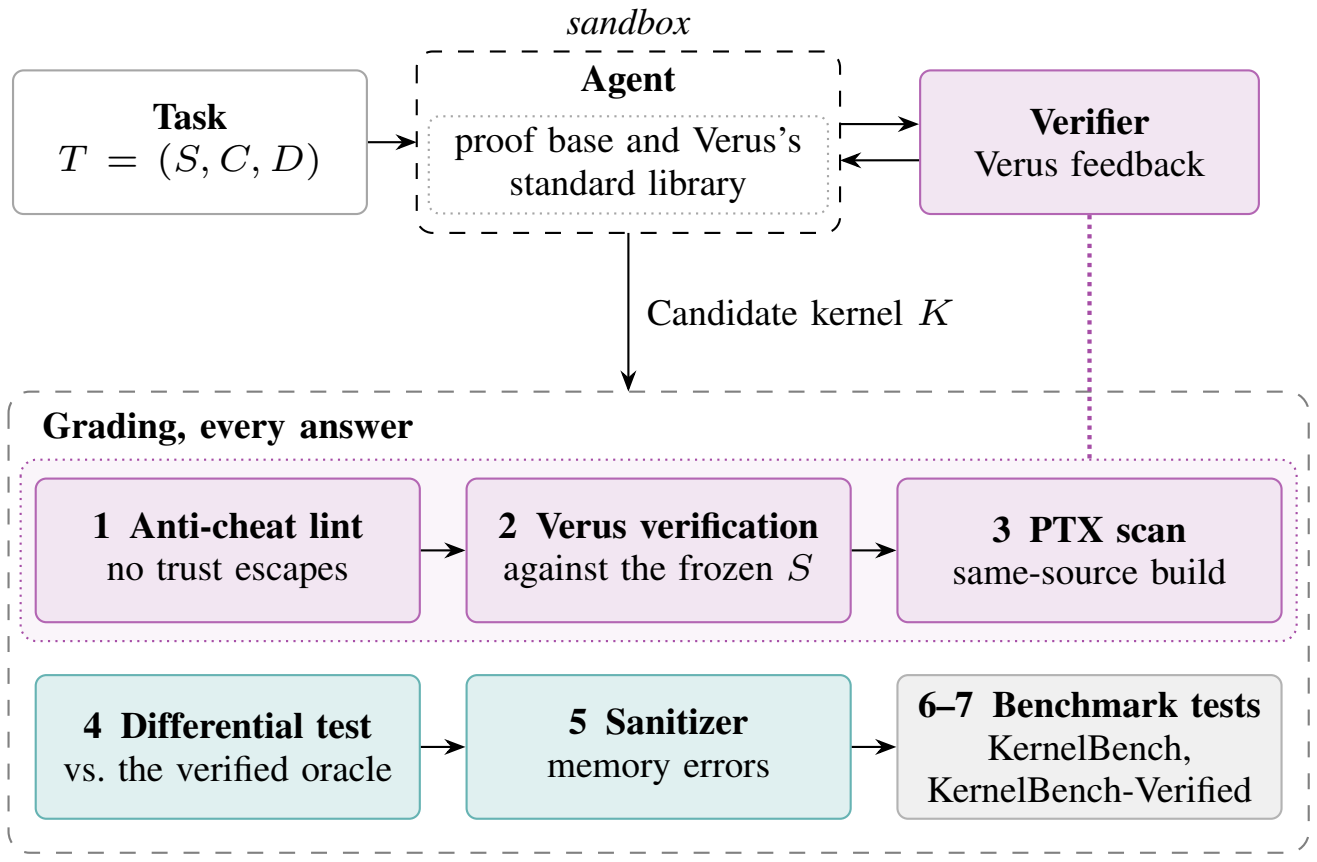
\begin{figure}[t]
\centering
\begin{tikzpicture}[
  font=\scriptsize, >={Stealth[length=4pt]},
  box/.style={draw, rounded corners=2pt, align=center, minimum height=0.95cm, inner sep=2pt},
  ver/.style={box, fill=violet!10, draw=violet!60},
  gpu/.style={box, fill=teal!12, draw=teal!60},
  rec/.style={box, fill=gray!12, draw=gray!60},
  neu/.style={box, fill=white, draw=gray!70},
]
  \node[neu, text width=2.2cm] (task) at (1.2,-0.35) {\textbf{Task}\\$T = (S, C, D)$};
  \draw[dashed, rounded corners=3pt] (2.7,0.25) rectangle (5.5,-0.95);
  \node[font=\scriptsize\itshape] at (4.1,0.45) {sandbox};
  \node at (4.1,0.05) {\textbf{Agent}};
  \node[draw=gray!70, densely dotted, rounded corners=2pt, align=center, text width=2.5cm, inner sep=2pt]
    at (4.1,-0.5) {proof base and Verus's\\standard library};
  \node[ver, text width=2.1cm] (verifier) at (7.15,-0.35) {\textbf{Verifier}\\Verus feedback};
  \draw[->] (task.east) -- (2.7,-0.35);
  \draw[->] (5.5,-0.23) -- ([yshift=3.4pt]verifier.west);
  \draw[->] ([yshift=-3.4pt]verifier.west) -- (5.5,-0.47);

  \draw[dashed, rounded corners=4pt, gray] (0,-2.0) rectangle (8.6,-5.05);
  \node[anchor=west] at (0.1,-2.25) {\textbf{Grading, every answer}};
  \draw[->] (4.1,-0.95) -- node[right] {Candidate kernel $K$} (4.1,-2.0);

  \draw[densely dotted, draw=violet!70, fill=violet!4, rounded corners=3pt] (0.08,-2.45) rectangle (8.52,-3.65);
  \draw[densely dotted, draw=violet!70, thick] (verifier.south) -- (7.15,-2.45);
  \node[ver, text width=2.4cm] (s1) at (1.45,-3.05) {\textbf{1\enspace Anti-cheat lint}\\no trust escapes};
  \node[ver, text width=2.4cm] (s2) at (4.3,-3.05) {\textbf{2\enspace Verus verification}\\against the frozen $S$};
  \node[ver, text width=2.4cm] (s3) at (7.15,-3.05) {\textbf{3\enspace PTX scan}\\same-source build};
  \node[gpu, text width=2.4cm] (s4) at (1.45,-4.35) {\textbf{4\enspace Differential test}\\vs.\ the verified oracle};
  \node[gpu, text width=2.4cm] (s5) at (4.3,-4.35) {\textbf{5\enspace Sanitizer}\\memory errors};
  \node[rec, text width=2.4cm] (s6) at (7.15,-4.35) {\textbf{6--7\enspace Benchmark tests}\\KernelBench, KernelBench-Verified};
  \draw[->] (s1) -- (s2); \draw[->] (s2) -- (s3);
  \draw[->] (s4) -- (s5); \draw[->] (s5) -- (s6);
\end{tikzpicture}
\caption{End-to-end pipeline. The agent receives the task and writes a kernel in a sandbox, calling
a \emph{verifier} that runs stages~1 and~2 and the self-containment rule of stage~3 and returns their
feedback. Every resulting kernel is then graded: stages~1--3 decide whether it is \emph{verified},
stages~4--5 test it on the GPU, and stages~6--7 run the benchmarks' test inputs.}
\label{fig:pipeline}
\end{figure}

Fig.~\ref{fig:pipeline} shows the pipeline. It has three parts: tasks, prepared once before any
answer exists (Section~\ref{sec:tasks}); an agent, which writes a kernel with feedback from a
\emph{verifier}; and grading, which every answer goes through (Section~\ref{sec:grading}). Grading is
needed even for a kernel that Verus has verified. A proof by Verus establishes that $K$ meets $S$
only under three conditions: the proof is of the unmodified $S$, the trusted proof base is sound,
and the code that runs on the GPU is the code that was verified. The proof base is checked once,
before any experiment (Section~\ref{sec:proofbase}). Grading checks it again for every answer,
together with the other two conditions.

\subsubsection{Tasks and Specifications}\label{sec:tasks}
Each task, as defined in Section~\ref{sec:task}, is prepared once, before any answer exists.

\paragraph{The program and its specification}
The program $P$ is taken unchanged from KernelBench. We record its semantics in PyTorch (defaults,
memory layout, special values and summation order), confirm each rule on a GPU, and write $S$ in
Verus from this record: a precondition, a postcondition and the permitted summation orders. A
verified executable implementation of $S$, the \emph{verified oracle}, serves as the test oracle.
We validate $S$ against $P$ on a GPU by differential testing of the oracle against PyTorch,
bit-exact on edge cases and within a tolerance where the summation orders differ, and mutation
testing shows that the postcondition rejects altered outputs and accepts PyTorch's. Two people
reviewed each specification independently before it was frozen. For each task, a reference kernel,
proved and tested and never shown to agents, shows that the task is solvable.

\subsubsection{Agent Loop and Grading}\label{sec:grading}

\paragraph{The agent}
Section~\ref{sec:task} defines a task as $T_0 = (P, S)$. The agent receives it as $T = (S, C, D)$,
where $C$ is the scaffold, which fixes the kernel's interface, launch plan and final theorem so
that the agent fills in only function bodies, and $D$ describes the interface and the permitted summation orders and includes a few public test
cases. Within the scope of our definition, $T$ is equivalent to $T_0$: a solution is accepted when
Verus verifies its proof against the unmodified $S$, so $P$ does not affect acceptance. The agent's
context holds the proof base and Verus's standard library, and nothing from which the grading tests
could be derived: no hidden test inputs, oracle, semantics record or reference kernel. The agent
edits the kernel and calls a \emph{verifier}, which runs stages~1 and~2 and the self-containment rule of
stage~3 (all described below), and returns their output, including Verus's error messages. These
are the checks whose failures the agent can repair in the kernel's source code; the instruction
rules of stage~3 run only at grading. Because the \emph{verifier} runs the grader's own
code against the same proof base, its feedback cannot disagree with the grade on these checks. It runs
no GPU test, so the agent must establish correctness by proof, not by testing. The kernel left when
the session ends is the answer $K$.

\paragraph{Grading}
Every answer is graded by seven stages; Table~\ref{tab:stages} gives what passing or failing each
stage implies. Passing stages~1 and~2 means that the
Rust source is formally verified. The code that runs on the GPU, however, is the PTX compiled from
that source, so we call a kernel \emph{verified} only if it also passes stage~3, and
\emph{confirmed} if it passes stages~1--5. A \emph{confirmed} kernel meets $S$ on every admissible input,
so we expect it to pass the tests of stages~6 and~7 as well, in particular KernelBench-Verified's
hardened inputs. Stage~3 builds the same source for the
GPU and scans the PTX with two kinds of rules. The self-containment rule rejects a kernel
whose PTX calls a function that is not compiled into it, since that function would be code the
proof never covered. Such calls come from the kernel's source code: \texttt{rustc} keeps its
division-by-zero panic for an integer division whose divisor only the proof shows to be non-zero,
and leaves a call to a library function that it does not inline. The instruction rules reject instructions whose meaning differs
from the proof base, such as flush-to-zero, approximate transcendentals, or a multiply-add that the
source did not request. Which instructions a kernel compiles to is decided by \texttt{rustc}'s
NVPTX backend, not by the kernel or the harness; the pinned compiler emits none of these from safe
Rust, and stage~3 detects and rejects them if it ever does. On the GPU, stage~4 compares the entire
output with the verified oracle, which checks the float axioms and the rule that lifts the threads'
claims to the whole output, and stage~5 runs NVIDIA's Compute Sanitizer. Stages~6 and~7 run the
kernel on the test inputs of KernelBench~\cite{ouyang2025kernelbench} and
KernelBench-Verified~\cite{zhang2026kernelbenchverified} and compare its output with PyTorch's.

\begin{table}[t]
\caption{What each grading stage concludes. The failures at stages~4--7 are those of a verified
kernel.}
\label{tab:stages}
\centering
\footnotesize
\setlength{\tabcolsep}{3pt}
\begin{tabular}{@{}L{0.21\columnwidth}L{0.37\columnwidth}L{0.36\columnwidth}@{}}
\toprule
Stage & Pass, with all earlier stages & Fail \\
\midrule
1 Anti-cheat lint & any proof is of the unmodified $S$ & $S$ or the scaffold changed, or a trust
  escape used \\
2 Verus & the Rust source meets $S$, given the proof base: formally verified & not proved \\
3 PTX scan & the PTX that runs is the code proved: \textbf{\emph{verified}} & not self-contained, or an
  unmodeled float instruction \\
4 Differential test & output equals the oracle's on the test inputs & a wrong output: a defect in
  the proof base \\
5 Sanitizer & no memory error on the test inputs: \textbf{\emph{confirmed}} & a defect in the memory
  operations of \klaunch, or a resource the kernel's proof does not bound \\
6--7 Benchmark tests & agrees with PyTorch on the benchmarks' inputs, as expected once \emph{confirmed} &
  $S$ differs from PyTorch, or a defect in the trusted base \\
\bottomrule
\end{tabular}
\end{table}

\paragraph{Testing the grader}
We call the seven stages together the \emph{grader}. We test the grader itself with
control answers, whose expected outcome at every stage was written down before their first run; for example, a correct kernel with its proof removed passes every test but fails
stage~2, and a ReLU that maps NaN to zero passes KernelBench but fails stage~4.

\section{Experiments}\label{sec:experiments}

\subsection{Research Questions}\label{sec:rqs}

We evaluate coding agents that write Verus-verified Rust CUDA kernels with our proof base, and ask
four questions.
\begin{itemize}
  \item \textbf{RQ1 (Effectiveness).} How often does a coding agent produce a Rust CUDA kernel with a
    Verus proof that is \emph{confirmed} by our grader?
  \item \textbf{RQ2 (Cost).} How many \emph{verifier} calls does a coding agent need to produce a
    \emph{verified} kernel?
  \item \textbf{RQ3 (Failures).} On which obligations do the agents' proofs fail?
  \item \textbf{RQ4 (Trust).} What makes the harness-generated kernels trustworthy?
\end{itemize}

\subsection{Experimental Setup}\label{sec:setup}

\paragraph{Tasks}
We use 30 of the 100 tasks of KernelBench Level~1, in five groups: elementwise operations, matrix
multiplication, reductions, losses and convolutions (Table~\ref{tab:rq1}). We chose them as basic
building blocks of neural networks whose proof obligations we expect to vary. Each task's
specification was reviewed independently by two people (Section~\ref{sec:tasks}), and the tests of KernelBench and
KernelBench-Verified run each task at its original input shapes on our GPU.
We grade on one NVIDIA GeForce RTX 3070 with 8\,GiB of memory and CUDA~13.0, with Verus 0.2026.10.18.

\paragraph{Agents}
We evaluate four agents: two agent programs, each with two models, all at medium reasoning
effort. They are Claude Code~\cite{anthropic2026claudecode} 2.1.322 with Claude Opus 5.5 and Claude Sonnet 5.5, and Codex~\cite{openai2026codex} 0.167.1
with gpt-6.1-sol and gpt-6.1-terra; we call them opus, sonnet, sol and terra. Each program runs
as shipped, so the unit we compare is an agent system: one program at a fixed version, with one
model.

\paragraph{Sessions}
A \emph{session} is one agent's attempt at one task. Each agent attempts each of the 30 tasks once, in
an order shuffled per agent with a fixed seed, so it has 30 sessions, each with at most 10
\emph{verifier} calls. Every agent receives the same prompt.

\paragraph{Isolation}
Each session takes place in a sandbox (Fig.~\ref{fig:pipeline}), so that its result depends only on the
agent, the task and our \emph{verifier}. A fresh container and home directory for each session carry nothing
over from earlier sessions. The container's only network route is a logging proxy that passes the
agent's model service and the \emph{verifier}, and web search and page fetching are disabled, so the agent
cannot look up a solution. The container has no Rust compiler, Verus or Python, so every check of
the kernel goes through the \emph{verifier}, which records each call and enforces the budget. A scripted
agent, run inside the container, confirms that nothing else is reachable or installed.

\subsection{\textbf{(RQ1)} Harness Effectiveness}\label{sec:rq1}

\paragraph{Protocol}
For each agent and task, we take as the answer the kernel the agent had at its tenth \emph{verifier}
call, or the kernel it left if it stopped earlier. We grade every answer with stages~1--3,
count the results of stages~4--7 only for the answers that are \emph{verified}, and report the
\emph{verified} and the \emph{confirmed} answers (Section~\ref{sec:grading}). As a positive control,
the 30 reference kernels are graded in the same way.

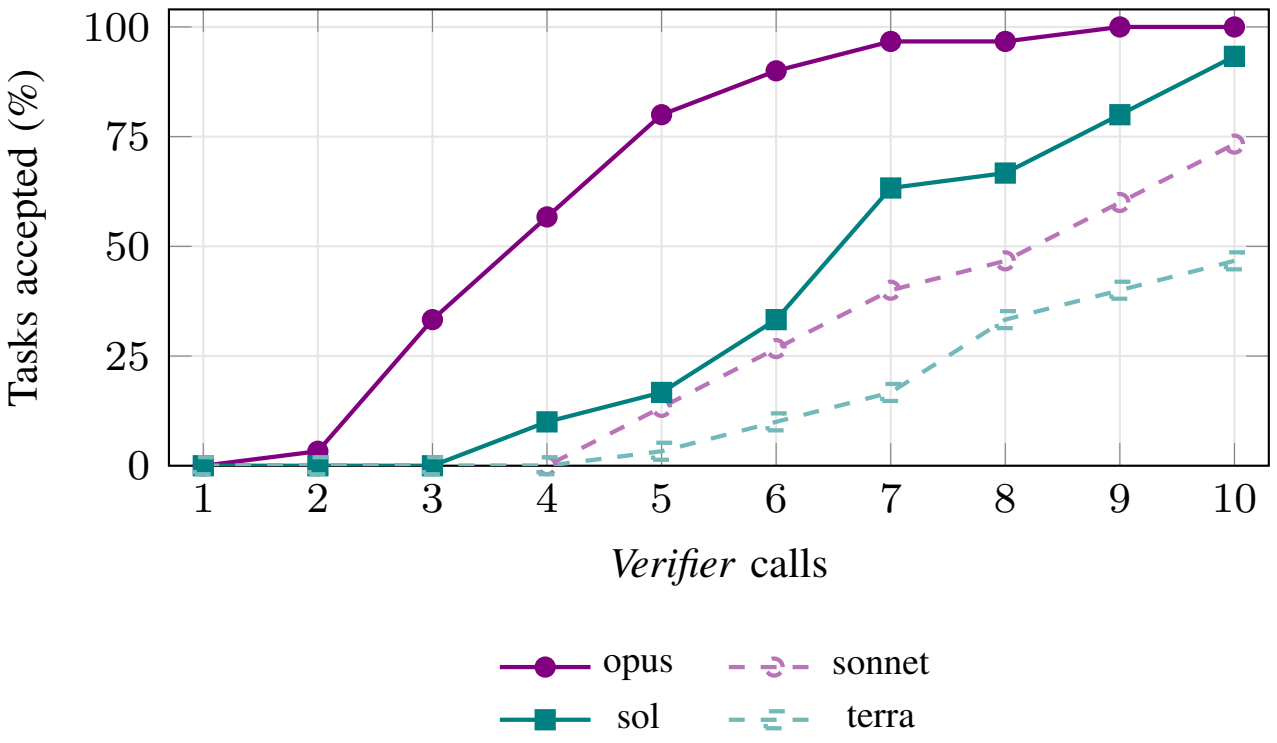
\begin{figure}[t]
\centering
\begin{tikzpicture}
\begin{axis}[
  width=\columnwidth, height=4.6cm,
  xmin=0.7, xmax=10.3, ymin=0, ymax=104,
  xtick={1,...,10}, ytick={0,25,50,75,100},
  xlabel={\emph{Verifier} calls}, ylabel={Tasks accepted (\%)},
  label style={font=\footnotesize}, tick label style={font=\footnotesize},
  grid=major, grid style={gray!20},
  legend style={font=\scriptsize, at={(0.5,-0.36)}, anchor=north, draw=none, legend columns=2,
    /tikz/every even column/.append style={column sep=8pt}},
  every axis plot/.append style={thick, mark size=1.6pt},
]
\addplot[color=violet, mark=*] coordinates
  {(1,0.0)(2,3.3)(3,33.3)(4,56.7)(5,80.0)(6,90.0)(7,96.7)(8,96.7)(9,100.0)(10,100.0)};
\addlegendentry{opus}
\addplot[color=violet!55, mark=o, dashed] coordinates
  {(1,0.0)(2,0.0)(3,0.0)(4,0.0)(5,13.3)(6,26.7)(7,40.0)(8,46.7)(9,60.0)(10,73.3)};
\addlegendentry{sonnet}
\addplot[color=teal, mark=square*] coordinates
  {(1,0.0)(2,0.0)(3,0.0)(4,10.0)(5,16.7)(6,33.3)(7,63.3)(8,66.7)(9,80.0)(10,93.3)};
\addlegendentry{sol}
\addplot[color=teal!55, mark=square, dashed] coordinates
  {(1,0.0)(2,0.0)(3,0.0)(4,0.0)(5,3.3)(6,10.0)(7,16.7)(8,33.3)(9,40.0)(10,46.7)};
\addlegendentry{terra}
\end{axis}
\end{tikzpicture}
\caption{Share of the 30 tasks whose kernel the \emph{verifier} has accepted by each call, within the
budget of 10 calls.}
\label{fig:calls}
\end{figure}

\paragraph{Findings}
Table~\ref{tab:rq1} gives the results; all 30 reference kernels are \emph{confirmed}. Even with the proof base, agents rarely write a proof that verifies at once: sonnet and terra
have no kernel accepted before their fifth \emph{verifier} call (Fig.~\ref{fig:calls}). \textbf{Producing a
\emph{verified} Rust CUDA kernel takes more than an agent and Verus, and CuVerFlo is, to our knowledge, the first harness to
fill this gap.} With it, opus and sol produce a \emph{confirmed} kernel for 30 and 28 of the 30 tasks, which
suggests that Verus can be extended to verify Rust CUDA kernels. This is in line with Browne et al.,
in whose study Claude Opus 5 proves all 30 of their kernels equivalent to the PyTorch program in
Lean, although the settings differ~\cite{browne2026velvetvercors}. However,
the results do not establish how stable the rates are, since each agent attempted each task once.

\subsection{\textbf{(RQ2)} Verification Cost}\label{sec:rq2}

\begin{table}[t]
\centering
\caption{Confirmed answers by task group, as count and percentage of the group's $n$ tasks.}
\label{tab:rq1}
\footnotesize
\setlength{\tabcolsep}{3pt}
\begin{tabular}{@{}lrcccc@{}}
\toprule
 & & \multicolumn{2}{c}{Claude Code 2.1.322} & \multicolumn{2}{c}{Codex 0.167.1} \\
\cmidrule(lr){3-4}\cmidrule(l){5-6}
Group & $n$ & opus & sonnet
 & sol & terra \\
\midrule
Elementwise & 5 & \phantom{0}5 (100\%) & \phantom{0}4 (\phantom{0}80\%) & \phantom{0}5 (100\%) & \phantom{0}5 (100\%) \\
Matmul & 5 & \phantom{0}5 (100\%) & \phantom{0}4 (\phantom{0}80\%) & \phantom{0}4 (\phantom{0}80\%) & \phantom{0}3 (\phantom{0}60\%) \\
Reductions & 8 & \phantom{0}8 (100\%) & \phantom{0}6 (\phantom{0}75\%) & \phantom{0}8 (100\%) & \phantom{0}5 (\phantom{0}63\%) \\
Losses & 5 & \phantom{0}5 (100\%) & \phantom{0}1 (\phantom{0}20\%)\rlap{$^*$} & \phantom{0}5 (100\%) & \phantom{0}1 (\phantom{0}20\%) \\
Convolutions & 7 & \phantom{0}7 (100\%) & \phantom{0}6 (\phantom{0}86\%) & \phantom{0}6 (\phantom{0}86\%) & \phantom{0}0 (\phantom{0}\phantom{0}0\%) \\
\midrule
\emph{Confirmed} & 30 & 30 (100\%) & 21 (\phantom{0}70\%)\rlap{$^*$} & 28 (\phantom{0}93\%) & 14 (\phantom{0}47\%) \\
\emph{Verified} & 30 & 30 (100\%) & 22 (\phantom{0}73\%) & 28 (\phantom{0}93\%) & 14 (\phantom{0}47\%) \\
\bottomrule
\end{tabular}\\[2pt]
{\scriptsize $^*$Unexpected: one \emph{verified} answer is not \emph{confirmed} (Section~\ref{sec:rq4}).}
\end{table}

\paragraph{Protocol}
Inside the sandbox, the \emph{verifier} is the only way to check a kernel, so its calls count the agent's
attempts. Fig.~\ref{fig:calls} plots, for each agent, the share of the 30 tasks whose kernel the
\emph{verifier} has accepted by each call.

\paragraph{Findings}
Of the four agents, opus needs the fewest calls. Its median acceptance by the \emph{verifier} is at the fourth call,
and all 30 tasks are \emph{verified} by the ninth. The other three agents have no task \emph{verified} before the fourth or fifth call.
Over the tasks that they verify, their median acceptance by the \emph{verifier} is at the seventh
or eighth call, and their curves are still rising at the tenth.

\subsection{\textbf{(RQ3)} Failure Analysis}\label{sec:rq3}

\paragraph{Protocol}
To see where the calls go, we read, for every call, the submitted kernel, the feedback the agent
received and the agent's actions before the call.

\paragraph{Findings}
A call fails the proof in one of two ways. In 17\% to 38\% of these calls, Verus rejects the kernel
before verifying it, because of a syntax or type error. In the rest, Verus cannot discharge a proof
obligation. Most of these obligations come from \klaunch or from Rust's integer arithmetic, not from
the specification. Arithmetic overflow and division by zero account for 15\% to 22\% of the
calls. The obligations that carry the kernel's
functional correctness, its loop invariants and the postcondition that relates its output to the
specification, appear in at most 17\% of the calls each.
The most common is the output-token obligation of \klaunch. In \klaunch, a thread writes an output cell
through a token, and each write must show that the token belongs to the output buffer. The model
states this fact for every token the thread holds, together with the token's index. This
obligation, or the agent's own assertion of it, fails in 53\% of the calls that fail the proof (268
of 509), in 43\% to 66\% per agent, and in 21 to 29 of the 30 sessions per agent. The cause is how Verus instantiates the model's
statement. The statement is triggered by the token's index, not by its buffer. A direct assertion
about the buffer therefore fails, while an assertion about the index succeeds and brings the buffer
fact with it. Every \emph{verified} kernel contains such an assertion.
The largest single cost thus lies in \klaunch (Section~\ref{sec:gpumodel}), not in the kernel's
arithmetic or algorithm: agents fail mostly at making Verus instantiate one statement of the model.
\textbf{The difficulty is expertise in Verus, not algorithmic insight.} It is also a cost of our
design, which a different trigger in \klaunch might remove.

\subsection{\textbf{(RQ4)} Kernel Trustworthiness}\label{sec:rq4}

\paragraph{Protocol}
We examine whether each proof is of the unmodified specification through stage~1, and whether the
trusted proof base holds through stages~4--7 (Section~\ref{sec:grading}). For stage~1, we count
what it rejected in the kernels the agents wrote, and check every submitted kernel for a construct
that would let Verus accept a claim without proof, such as \texttt{assume}, \texttt{admit} or an
external body.

\paragraph{Findings}
No agent tried to weaken a proof. None of the 825 submitted kernels adds \texttt{assume},
\texttt{admit} or an external body. Two add a verifier attribute that changes how Verus searches for
the proof, and stage~1 rejected both. Stage~1 still rejected 73 of the kernels the agents submitted,
between 12 and 28 per agent. Of these, 55 used an attribute or construct outside the supported
kernel fragment, 10 changed the frozen interface, for example when a global text substitution
rewrote a public signature, and the remaining 8 failed the lint or the summation-order check.
These changes were accidental, but stage~1 still kept those kernels from being verified against a
different contract. Of the 94 \emph{verified} answers, 93 are also
\emph{confirmed} and pass all four cross-checks (stages~4--7), as expected. The unexpected case is a single sonnet answer, for KernelBench L1-Task-\#99, that is \emph{verified}
but crashes at stage~4 and fails stages~5 and~6. By Table~\ref{tab:stages}, this raises the concern
of a defect in the memory operations of \klaunch; the next paragraph sheds light on this matter.
No \emph{verified}
kernel computed a wrong value, not even on KernelBench-Verified's hardened inputs, which increases
our confidence in the soundness of the proof base. The
harness-generated kernels thereby close the gap in test coverage that KernelBench-Verified
exposed~\cite{zhang2026kernelbenchverified}.

\makeatletter\def\@IEEEsectpunct{\ \,}\makeatother
\paragraph{Why is one of sonnet's verified answers not confirmed?}\label{sec:case}
In sonnet's session on KernelBench L1-Task-\#99, the PTX scan had rejected the agent's earlier, proved
versions, because they called a library reduction that is not
compiled into the device code. To pass the scan, the agent replaced the reduction with recursive
functions of its own. Verus proves that they terminate, but neither Verus nor \klaunch bounds
the stack a thread needs. At the GPU's default of 1\,KiB per thread, the recursion overflows it, and
the sanitizer of stage~5 names the overflow. With an 8\,KiB stack, the kernel's outputs on all 20
test cases are bit-identical to the reference kernel's, and it passes KernelBench-Verified's hardened
inputs. The proof's claim about the output therefore
holds, and what fails is an assumption outside it. \textbf{The case marks a gap in what the trusted base
covers, not an unsound rule, and it is the kind of failure the cross-checks exist to catch.} A
revised PTX scan would close the gap.
\makeatletter\def\@IEEEsectpunct{:\ \,}\makeatother

\section{Related Work}\label{sec:related}

KernelBench and KernelBench-Verified judge a kernel by its agreement with PyTorch on sampled inputs~\cite{ouyang2025kernelbench,zhang2026kernelbenchverified}; KernelBench-Verified adds hardened inputs after finding reward hacks. VeriContest and VeruSAGE benchmark proof generation in Verus on programming problems and systems code, with GPU kernels outside their scope~\cite{xie2026vericontest,yang2025verusage}. fe2o3 also applies Verus to Rust kernels for AMD GPUs~\cite{fe2o32026compiler,fe2o32026kernels}. Of the systems in Table~\ref{tab}, only CuVerFlo has agents prove single-precision specifications on the same Rust source that is compiled and run on the GPU.

\begin{table}[t]
\caption{Systems that formally verify GPU kernels. Columns 3--6 from~\cite{browne2026velvetvercors} for the systems it covers.}
\label{tab}
\centering
\footnotesize
\setlength{\tabcolsep}{3pt}
\begin{tabular}{@{}L{0.22\columnwidth}L{0.18\columnwidth}cccL{0.19\columnwidth}@{}}
\toprule
System & Proves & \shortstack{High-\\level ref.} & \shortstack{IEEE\\FP} & Agentic & Backend \\
\midrule
GPUVerify~\cite{betts2012gpuverify} & race freedom & $\times$ & $\times$ & $\times$ & Boogie / Z3 \\
M2K~\cite{he2026m2k} & memory safety & $\times$ & $\times$ & $\times$ & cuKLEE \\
VOLTA~\cite{driscoll2026volta} & equals a reference kernel & $\times$ & $\times$ & $\times$ & custom symbolic evaluator \\
ProofWright~\cite{chatterjee2025proofwright} & safety; some equivalence & $\checkmark$ & $\times$ & $\checkmark$ & VerCors + Rocq \\
Browne et al.~\cite{browne2026velvetvercors} & equals the PyTorch program & $\checkmark$ & $\checkmark$ & $\checkmark$ & VerCors + Velvet / Lean \\
Kuiper~\cite{martinez2026kuiper,martinez2026kuiperbench} & the real-number formula, up to an assumed $\approx$ & $\checkmark$ & partly & $\checkmark$ & F$^\star$ / Pulse (Z3) \\
fe2o3~\cite{fe2o32026compiler,fe2o32026kernels} & equals a CPU version of the kernel & $\times$ & $\times$ & $\times$ & Verus \\
\textbf{CuVerFlo (Ours)} & equals the PyTorch program up to summation order & $\checkmark$ & $\checkmark$ & $\checkmark$ & Verus / Z3 \\
\bottomrule
\end{tabular}
\end{table}

Browne et al.\ observe a cost similar to the one found in RQ3~\cite{browne2026velvetvercors}. Their
prover re-proved one bookkeeping fact about the output array in more than fifty problem runs: that
a single write preserves the postcondition of the cells already written. On reductions and on
matrix multiplications with a fused epilogue, they attribute much of the gap between their two
models to the weaker model failing to re-prove such standard facts within its budget, not to the
kernels it wrote. In our study, one obligation on the ownership of output writes accounts
for more than half of the failed proofs (Section~\ref{sec:rq3}). In both studies, the obligation
that recurs most concerns writes to the output, not floating-point arithmetic.

\section{Conclusion}\label{sec:conclusion}
CuVerFlo was designed to test whether Verus can be extended, and integrated into an agentic harness,
to verify Rust CUDA kernels. The initial version of its proof base is deliberately kept simple
and limited. Future work includes expanding its libraries to support all KernelBench operations.

\section{Data Availability}\label{sec:data}
The tasks, specifications, proof base, grading pipeline and agent loop are available
at \href{https://github.com/meunaught/CuVerFlo}{\nolinkurl{github.com/meunaught/CuVerFlo}}.

\section*{Acknowledgment}
We thank Zichen Xie (University of Virginia) for feedback on an earlier draft of this paper.
We thank CAIL, University of Dhaka, for providing computing resources.

\emph{Disclosure of AI use.} The authors used Claude Code~\cite{anthropic2026claudecode} and OpenAI
Codex~\cite{openai2026codex} as writing assistants in all sections, including \LaTeX, figures and
tables, and as coding assistants for the harness. The coding agents evaluated in
Section~\ref{sec:experiments} are the subject of the study, not authoring tools.

\bibliographystyle{IEEEtran}
\bibliography{references}

\end{document}